\documentclass[aps,prx,reprint,superscriptaddress,floatfix,amsmath,amssymb]{revtex4-2}

\usepackage{mathtools,bm}
\usepackage{graphicx}
\usepackage{xcolor}
\usepackage[colorlinks=true,linkcolor=blue,citecolor=blue,urlcolor=blue]{hyperref}

\allowdisplaybreaks

\newcommand{\dd}{\mathrm{d}}
\newcommand{\ii}{\mathrm{i}}
\newcommand{\e}{\mathrm{e}}
\newcommand{\Ai}{\operatorname{Ai}}
\newcommand{\erf}{\operatorname{erf}}

\newcommand{\Order}{\mathcal{O}}

\newcommand{\bC}{\bm{C}}

\newcommand{\cM}{\mathcal{M}}

\graphicspath{{figure_airy/}}

\begin{document}

\title{A Unified Approach to Asymptotics Beyond All Orders: I. Renormalizing the Rainbow}

\author{Minhui Zhu}
\email{minhui.zhu@anl.gov}
\affiliation{Data Science and Learning Division, Argonne National Laboratory, Lemont, Illinois 60439, USA}
\affiliation{University of Chicago, Chicago, Illinois 60637, USA}

\author{Nigel Goldenfeld}
\email{nigelg@ucsd.edu}
\affiliation{Department of Physics, University of California San Diego, 9500 Gilman Drive, La Jolla, California 92093, USA}

\date{\today}

\begin{abstract}
We develop a generalized perturbative renormalization group (RG) framework for asymptotics beyond all orders, demonstrating its ability to identify scale separations automatically, generate uniform approximations systematically, and resum exponentially small corrections beyond all algebraic orders.
Using the Airy equation as a canonical toy example, we apply the same RG principle at three distinct stages of the large-$|z|$ asymptotic analysis, where the Stokes phenomenon emerges.
First, we construct a singular perturbation problem from the small-parameter-free equation by expanding around a large length scale.  Perturbative RG automatically gives two exponential phase modes and the geometric prefactor $z^{-1/4}$, while higher orders yield the factorially divergent asymptotic series in inverse powers of the large scale.
Second, treating the residual after optimal truncation as a perturbation, we derive exact coupled RG amplitude equations governing the evolution of the Stokes coefficients across the complex plane.
These equations explicitly track the exponential hierarchy of the coupling terms and reproduce the Airy solution to high precision upon direct numerical integration.
Integrating the dominant angular coupling gives an explicit integral profile incorporating all algebraic orders across the Stokes layer, whose algebraic expansion recovers Berry's error-function smoothing and finite-$\rho$ corrections.
Retaining all couplings but evaluating them at the bare amplitudes recovers the first stage of hyperasymptotics in Dingle's terminants.
Finally, we exploit the exponential hierarchy of the full coupling matrix by separating the diagonal terms from the cross-couplings between the two modes.
Applying perturbative RG a third time, to the amplitude equations from the second RG, we iteratively resum the feedback between the two modes to arbitrary exponential order while keeping the original truncation order $N$ fixed.
The resulting uniform approximations converge to the Borel-resummed Airy solution.
More broadly, this generalized RG demonstration establishes a powerful, efficient and unified framework for ubiquitous asymptotics-beyond-all-orders problems across mathematics and physics: it generates its own basis automatically, tracks orders systematically across scales, and delivers high-accuracy uniform approximations, unifying distinct asymptotic methods and breaking into new nonperturbative regimes.
\end{abstract}

\maketitle

\section{Introduction}
\label{sec:airy-overview}

\begin{figure}[t]
 \includegraphics[width=\columnwidth]{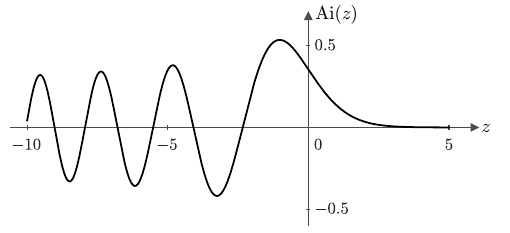}
 \caption{The Airy function $\Ai(z)$ on the real axis, oscillating with slowly decaying amplitude for $z<0$ (the light and dark fringes of the rainbow) and decaying exponentially for $z>0$ (the shadow side of the rainbow).}
 \label{fig:airy-real}
\end{figure}

In 1838, Airy proposed an integral formula for the amplitude of the caustic rays in rainbows, now known as the \textit{Airy function} $\Ai(z)$ (Fig.~\ref{fig:airy-real}), which satisfies the \textit{Airy equation}~\cite{airy1838intensity}
\begin{equation}
 \frac{\dd^2y}{\dd z^2}-zy=0.
 \label{eq:airy}
\end{equation}
The Taylor expansion of $\Ai(z)$ converges for all $z$, but very slowly for $|z|\gg 1$, causing difficulties in numerical evaluation.
In the 1850s, Stokes constructed large-$|z|$ divergent asymptotic expansions on the real axis, whose early terms approached the desired numerical value rapidly, but later terms eventually diverged in an oscillatory manner~\cite{stokes1851numerical}.  Specifically:
\begin{widetext}
\begin{equation}
\label{eq:airy-expansion-real}
\Ai(z)\sim
\begin{cases}
\displaystyle
\frac{z^{-1/4}\e^{-\rho}}{2\sqrt{\pi}}
\left(1-\frac{5}{72\rho}
+\frac{385}{10368\rho^2}-\cdots\right),
& z>0,\\[1.2em]
\displaystyle
\frac{(-z)^{-1/4}}{\sqrt{\pi}}
\left[
\sin\!\left(\rho+\frac{\pi}{4}\right)
\left(1-\frac{385}{10368\rho^2}+\cdots\right)
-\cos\!\left(\rho+\frac{\pi}{4}\right)
\left(\frac{5}{72\rho}-\cdots\right)
\right],
& z<0,
\end{cases}
\end{equation}
\end{widetext}
where $\rho\equiv \frac{2}{3} |z|^{3/2}$.
Despite the divergent tail, this expansion gives an exponentially accurate approximation if truncated at its smallest term, a practice now known as \textit{optimal truncation}.  The divergent expansion approximation is numerically far more efficient than the convergent Taylor expansion~\cite{stokes1851numerical,dingle1973asymptotic,costin1999optimal}, a ``devil's invention'' that astonished the nineteenth-century mathematician Abel~\cite{boyd1999devil} and continues to perplex more than 150 years later.

A second puzzle in the expansions~\eqref{eq:airy-expansion-real} is how the shadow-side expansion ($z>0$, see Fig.~\ref{fig:airy-real}), which contains only a single decaying exponential mode, connects to the two interfering oscillatory modes on the illuminated side ($z<0$, see Fig.~\ref{fig:airy-real}), responsible for the bright and dark rainbow fringes~\cite{berry2015tails}.
By continuing $z=|z|\e^{\ii\theta}$ to the complex plane, Stokes found that the constant coefficient of one exponential mode changes discontinuously across certain rays, later called \textit{Stokes lines} ($\theta=0,\pm 2\pi/3$)~\cite{stokes1864discontinuity}.
This jump appears paradoxical because the Airy function is entire everywhere on the complex plane~\cite{olver1997asymptotics}.
Along another set of rays, the \textit{anti-Stokes lines} ($\theta=\pm\pi/3,\pi$), the two exponential factors have equal magnitude and exchange dominance as the angle crosses these rays.
The coefficient switching, known today as the \textit{Stokes phenomenon}, has been found widely in mathematical and physical problems~\cite{boyd1999devil,vanspaendonck2022painleve,chapman2006gravity}.

Resolving how this second mode emerges across a Stokes line is a central problem of \textit{asymptotics beyond all orders} (sometimes known as \textit{exponential asymptotics}), and of major importance in problems of pattern formation and many other areas of theoretical physics~\cite{kruskal1991asymptotics,boyd1999devil,segur2012asymptotics}.  A variety of approaches have emerged to handle this problem.
To ``smooth this Victorian discontinuity,'' Berry examined the remainder after optimal truncation and showed that the Stokes multiplier in the optimally truncated expansion transitions smoothly via a leading error-function profile~\cite{berry1988victorian,berry1989uniform} and is not in fact discontinuous.
Physically, an exponentially small correction becomes comparable to the subdominant mode near the Stokes line, appearing either through resummation of the discarded tail or as a smooth variation of the amplitude coefficients multiplying the truncated series.
Olde Daalhuis et al.\ obtained the same leading profile directly using \textit{matched asymptotic expansions}, treating the narrow angular neighborhood of a Stokes ray as a boundary layer~\cite{olde1995stokes}.
Subsequent work established the scope of error-function universality as well as other smoothing profiles~\cite{chapman1996nonuniversality,costin1999optimal,nemes2022dingle,howls2025smoothing}.
Using Dingle's \textit{terminants}, Berry and Howls further developed \textit{hyperasymptotics}, re-expanding the exponentially small remainder through successive optimal truncations~\cite{dingle1973asymptotic, berryhowls1990hyperasymptotics,berryhowls1991saddles,berry1991asymptotics,NIST:DLMF}.
In a parallel line of work, \'Ecalle's \textit{resurgence theory} chooses to retain the entire divergent expansion within formal \textit{transseries} and uses \textit{Borel resummation} and Borel-plane singularity analysis to derive connection formulas across Stokes lines~\cite{ecalle1981fonctions,costin1998borel,dorigoni2019resurgence,aniceto2019primer}.  Overall, there are a variety of specialized techniques that have been developed using heroic insights and efforts.  However, a unified and even mechanical approach to these problems remains elusive, and this is the challenge we try to address here.

The purpose of this paper is to develop renormalization group (RG) methods that provide a (relatively) straightforward and systematic approach to exponential asymptotics.
The completion of this goal would round out the program that began in the 1990s with the successful application of RG to conventional singular perturbation theory with power law and logarithmic expansions~\cite{chen1996renormalization} that have been encountered in problems ranging from low Reynolds number fluid mechanics~\cite{veysey2007simple} to the ringdown of gravitational waves observed from black hole mergers~\cite{abbott2016observation,okounkova2017numerical}.

Renormalization group (RG) methods were originally developed in the 1950s to resum logarithmic divergences in quantum electrodynamics~\cite{stueckelberg1953normalisation,gellmann1954quantum}, and gained prominence in the 1960--70s by explaining universality and computing critical exponents at phase transitions~\cite{widom1965equation,kadanoff1966scaling,wilson1971renormalization,goldenfeld2018lectures}.
In the 1990s, perturbative RG was extended to differential equations, starting from anomalous scaling in nonlinear diffusion, turbulent burst propagation and traveling-wave selection, and soon covering a wide range of singular perturbation problems normally treated by distinct, problem-specific techniques such as multiple-scales analysis, WKB approximations, asymptotic matching, and reductive perturbation theory~\cite{goldenfeld1990anomalous,chen1991renormalization,chen1992turbulent,paquette1994structural,chen1994renormalization,chen1996renormalization,kunihiro1995geometrical}.
Subsequent work pushed RG applications to harder singular problems such as low-Reynolds-number viscous flows, a classic switchback problem where matched asymptotics requires inserting infinitely many intermediate logarithmic terms that RG generates automatically~\cite{veysey2007simple,goldenfeld2024plenty}.

Across these different singular perturbation problems, perturbative RG relies on a single principle and a streamlined procedure: starting from a failing naive perturbation series due to secular divergence across scales, absorbing those divergences into renormalized parameters at an arbitrary scale $\mu$, deriving the RG equation by imposing $\mu$-independence, and directly solving the correct slow modes, without guessing hidden scales or performing matching.
In this process, perturbative RG generates its own asymptotic basis from the RG flow itself without presuming a basis like power laws or logarithms, usually yielding uniform approximations that reduce to conventional asymptotic results in their respective regimes and, in some cases, provide higher accuracy more efficiently.
For a pedagogical introduction, see Chap.~10 of Goldenfeld's book~\cite{goldenfeld2018lectures}, and see the simple linear example in Sec.~III.A of Chen et al.~\cite{chen1996renormalization} for a toy case.
Until now, however, perturbative RG has improved asymptotics limited to algebraic orders. Asymptotics beyond all algebraic orders have remained outside this framework, and existing approaches mainly stay in successive optimal truncation with Stokes smoothing and Borel--\'Ecalle resurgence.
A natural question is whether the same perturbative RG procedure can capture contributions that are invisible to all algebraic orders.

In this paper, we show how to do so by applying the same perturbative RG principle at different stages of the asymptotic analysis, where each RG calculation itself reveals further separations of scales, and we exploit them to formulate a new perturbation problem amenable to the same RG treatment.
In the case of the Airy equation, three such problems arise naturally along the way.
This allows us to unambiguously track the orders and systematically improve the approximation across algebraic and exponential scales without ad hoc matching or leaving physical space.
We choose the Airy equation as a canonical test case precisely because its extensive literature allows us to benchmark each stage of our approach against known analytical and numerical results.
Along the way, we obtain a unified RG derivation of classical results in exponential asymptotics and construct systematically improvable approximations at fixed truncation order.
In Section~\ref{sec:phase-RG}, we first show how to formulate a singular perturbation problem from the $\epsilon$-free Airy equation, and then apply standard perturbative RG to derive the exponential phase modes, the $z^{-1/4}$ prefactor, and their divergent asymptotic series without prescribing any WKB ansatz.
In Section~\ref{sec:residual-RG}, we treat the optimal truncation residual as a perturbation and apply RG again to obtain the exact coupled amplitude equations for the two Stokes coefficients.
Simply integrating over the dominant angular coupling gives an explicit transition profile of the subdominant coefficient across the Stokes line, automatically incorporating all algebraic orders.
Leading algebraic expansions recover Berry's error-function smoothing and finite-$\rho$ corrections~\cite{berry1989uniform,olde1995stokes,olver1990stokes}.
Alternatively, retaining the full coupling matrix and approximating the amplitude vector on the RHS by its bare value recovers the first stage of hyperasymptotics and the classical exponentially improved remainder in terms of Dingle's terminants~\cite{dingle1973asymptotic,NIST:DLMF}.
In Section~\ref{sec:feedback-RG}, we exploit the exponential hierarchy of the full coupling matrix and treat the feedback between the two modes across the Stokes layer as a perturbation.
Applying RG repeatedly to both Stokes coefficients reduces the error to $\Order(\e^{-2(3^j+1)\rho})$ after $j$ steps at fixed $N$.
Exploiting the angular ordering of the couplings further extends the approximation uniformly across all angles.
We recover \'Ecalle's Stokes jump as $\rho\to\infty$ and the Borel-resummed solution by iteration at fixed large $\rho$~\cite{borel1899memoire,ecalle1981fonctions}.
In Section~\ref{sec:conclusion}, we summarize how the well-studied Airy equation provides a stringent test of both the accuracy and the unifying power of perturbative RG in asymptotics beyond all orders.
We then outline how extending this approach to more general nonlinear problems, higher-order Stokes phenomena and beyond could simplify otherwise laborious calculations, improve asymptotic accuracy, and enable new physical predictions beyond the practical reach of existing methods.
These extensions will be presented in a forthcoming paper~\cite{zhu2026nonlinear}.

\section{RG from a constant scale approximation: constructing the Airy asymptotic expansion}
\label{sec:phase-RG}

Previous WKB and perturbative RG treatments typically start from an equation containing an explicit small parameter $\epsilon$,
\begin{equation}
    \epsilon^2 y'' - Q(z)y = 0,
\end{equation}
and introduce a Liouville--Green stretched variable by hand before RG extracts the physical-optics prefactor $Q^{-1/4}$, but leave how to derive the geometric-optics phase itself via RG an open question~\cite[Sec.~III.F]{chen1996renormalization}.
Here we start directly from the $\epsilon$-free Airy equation, expand around an arbitrary reference point $\mu$ at large $|z|$, and then apply perturbative RG, solving the geometric-optics exponential phase and the $z^{-1/4}$ prefactor and finding the power expansion as higher-order RG results.

\subsection{Identifying a perturbation problem in an \texorpdfstring{$\epsilon$}{epsilon}-free ODE}

For the Airy equation at large $|z|$, Stokes observed that over a small increment $\delta z$, the relative variation of the coefficient $z$ is negligible and made a local constant approximation~\cite{stokes1851numerical}.
Following this idea, we choose an arbitrary reference point $\mu$ near $z$ ($|\mu|\sim |z| \gg 1$) and write $z=\mu+\delta z$, which gives 
\begin{equation}
 \frac{\dd^2y}{\dd(\delta z)^2}=\mu y+\delta z\,y.
 \label{eq:phase-frozen-equation}
\end{equation}
Using the method of dominant balance, we rescale $\delta z=\mu^a t$ with $t=\Order(1)$ and find $a=-1/2$, casting Eq.~\eqref{eq:phase-frozen-equation} into a standard perturbation problem:
\begin{equation}
 y_{tt}-y=\epsilon t\,y ,\qquad
 t=\sqrt\mu\,(z-\mu),\qquad
 \epsilon=\mu^{-3/2}.
 \label{eq:phase-local-scale}
\end{equation}
Here, the zeroth-order problem has exact exponential solutions, and the variation around $\mu$ becomes the perturbation term.
Therefore, we turn Stokes's slow-variation argument~\cite{stokes1851numerical} into a standard perturbation problem so we can apply the established perturbative RG next.

\subsection{The naive perturbation expansion}

We expand $y=y_0+\epsilon y_1+ \cdots$ in Eq.~\eqref{eq:phase-local-scale}. The zeroth order solution is
\begin{equation}
    y_0=A_+^{(0)}\e^t+A_-^{(0)}\e^{-t}.
\end{equation}
The first order equation is
\begin{equation}
 (\partial_t^2-1)y_1=t\,y_0.
 \label{eq:phase-first-order}
\end{equation}
Solving $y_1$ using the Green's function $G(t,s)=\sinh(t-s)$, we obtain
\begin{align}
 y_1(t)
 &=\int_0^t\sinh(t-s)\,s
       \bigl(A_+^{(0)}\e^s+A_-^{(0)}\e^{-s}\bigr)\,\dd s
 \nonumber\\*
 &=\sum_{\sigma=\pm1}A_\sigma^{(0)}\e^{\sigma t}
       \left(\frac{\sigma t^2}{4}-\frac t4\right)
   +\frac{A_+^{(0)}+A_-^{(0)}}4\sinh t.
 \label{eq:phase-green-correction}
\end{align}
Notice the first term in Eq.~(\ref{eq:phase-green-correction}) is secular compared to $y_0$ as $t$ grows and we obtain a divergent naive expansion
\begin{multline}
 y(t)=\sum_{\sigma=\pm1}A_\sigma^{(0)}\e^{\sigma t}
 \biggl[1+\epsilon\left(\frac{\sigma t^2}{4}-\frac t4\right)\\
       + \text{regular terms} +\Order(\epsilon^2)\biggr].
 \label{eq:phase-local-correction}
\end{multline}

\subsection{Perturbative renormalization and the RG equation}
\label{sec:phase-RG-eq}

Usually in perturbative RG, an arbitrary reference scale will be introduced here to offset the secular divergence from $t$~\cite{chen1996renormalization}. Here, we already have an arbitrary offset $\mu$ hidden in $t=\sqrt{\mu}(z-\mu)$, so we conveniently adopt it and restore $z$.
Then we go back to the standard procedure, where the divergence is absorbed into renormalized amplitudes $A_\pm(\mu)$ and Eq.~\eqref{eq:phase-local-correction} becomes
\begin{multline}
 y(z;\mu)=\sum_{\sigma=\pm1}A_\sigma(\mu)
 \e^{\sigma\sqrt\mu(z-\mu)}\\
 \times\left[1+\frac{\sigma(z-\mu)^2}{4\sqrt\mu}
          -\frac{z-\mu}{4\mu}+\Order(\mu^{-3})\right].
 \label{eq:phase-local-solution}
\end{multline}
Since the original equation~\eqref{eq:airy} is independent of the arbitrary point $\mu$, we impose the RG invariance condition $\partial_\mu y_\sigma(z;\mu)=0$ at fixed $z$ and obtain the RG equations
\begin{equation}
 \boxed{\frac{\dd A_\pm}{\dd\mu}
 =\left(\pm\sqrt\mu-\frac1{4\mu}
             +\Order(\mu^{-5/2})\right)A_\pm.}
 \label{eq:phase-RG-flow}
\end{equation}
Solving Eq.~\eqref{eq:phase-RG-flow} and setting $\mu=z$ gives
\begin{align}
 A_\sigma(z)
 &=C_\sigma z^{-1/4}\e^{\sigma\frac23z^{3/2}}
       [1+\Order(z^{-3/2})],
 \nonumber\\
 y(z)&=\sum_{\sigma=\pm1}C_\sigma z^{-1/4}\e^{\sigma\zeta}
       [1+\Order(\zeta^{-1})],\qquad \zeta=\frac23z^{3/2},
 \label{eq:phase-RG-modes}
\end{align}
where the geometric phase $\pm\zeta$ and physical-optics prefactor $z^{-1/4}$ are immediately resolved from this first order RG calculation.
The integration constants $C_\pm$ can be obtained by boundary data. Using the large-positive-$z$ behavior of $\Ai(z)$ in Eq.~\eqref{eq:airy-expansion-real} recovers $C_-=1/(2\sqrt{\pi})$ and $C_+=0$.

\subsection{Higher orders and the coefficient recurrence}
\label{sec:coefficient-expansion}

At second order, $(\partial_t^2-1)y_2=t\,y_1$ has the particular solution
\begin{equation}
 y_2=\sum_{\sigma=\pm1}A_\sigma\e^{\sigma t}
 \left(\frac{t^4}{32}-\frac{5\sigma t^3}{48}
       +\frac{5t^2}{32}-\frac{5\sigma t}{32}\right).
 \label{eq:phase-second-order}
\end{equation}
Only the linear secular term survives differentiation with respect to $\mu$ at $\mu=z$, so the second-order RG equation is
\begin{equation}
 \frac{\dd A_\sigma}{\dd\mu}
 =\left(\sigma\sqrt\mu-\frac1{4\mu}
  -\frac{5\sigma}{32\mu^{5/2}}+\Order(\mu^{-4})\right)A_\sigma,
 \label{eq:phase-second-flow}
\end{equation}
which reproduces the next term in the asymptotic series,
\begin{equation}
 y(z)=\sum_{\sigma=\pm1}C_\sigma z^{-1/4}\e^{\sigma\zeta}
   \left[1+\frac{5\sigma}{72\zeta}+\Order(\zeta^{-2})\right].
 \label{eq:phase-first-Airy-coefficient}
\end{equation}

Because the perturbation expansion is ordered in $\epsilon=\mu^{-3/2}$, setting $\mu=z$ organizes all higher RG corrections into inverse powers of $\zeta\propto z^{3/2}$.
Substituting the RG-generated ansatz
\begin{equation}
 y(z)\sim\sum_{\sigma=\pm1}C_\sigma z^{-1/4}\e^{\sigma\zeta}
       \sum_{n=0}^{\infty}u_n(\sigma\zeta)^{-n}
 \label{eq:constructed-Airy-series}
\end{equation}
directly into Eq.~\eqref{eq:airy} and matching powers of $\zeta^{-1}$ gives the recurrence
\begin{equation}
 u_0=1,\qquad
 \frac{u_{n+1}}{u_n}
 =\frac{(n+1/6)(n+5/6)}{2(n+1)},
 \label{eq:coefficient-derived-recurrence}
\end{equation}
with closed-form solution
\begin{equation}
 u_n=\frac{\Gamma(n+1/6)\Gamma(n+5/6)}
 {2^n\Gamma(1/6)\Gamma(5/6)\Gamma(n+1)}.
 \label{eq:coefficient-product-solution}
\end{equation}
Notice that at every finite order in $\epsilon=\mu^{-3/2}$, the forcing on the two exponential modes stays independent, i.e., all finite-order RG equations for $A_+(\mu)$ and $A_-(\mu)$ remain strictly decoupled.

\subsection{Late terms and optimal truncation}

From Eq.~\eqref{eq:coefficient-product-solution}, $u_n$ grows factorially at large $n$,
\begin{equation}
 u_n\sim\frac{\Gamma(n)}{2\pi\,2^n}.
 \label{eq:coefficient-flow-limit}
\end{equation}
Denoting $\rho\equiv|\zeta|=\frac{2}{3}|z|^{3/2}$, the ratio of the magnitudes of successive terms only depends on $n$ and $\rho$,
\begin{equation}
 \frac{|u_{n+1}(\sigma\zeta)^{-n-1}|}
      {|u_n(\sigma\zeta)^{-n}|}
 =\frac{(n+1/6)(n+5/6)}{2(n+1)\rho}
 \sim\frac{n}{2\rho},
 \label{eq:coefficient-term-size}
\end{equation}
which shows that the size of terms in the asymptotic expansion first decreases until $n\approx 2\rho$ and then increases.
Since $2\rho$ is generally not an integer, we round down to find the optimal truncation at the $N$th term and retain all the terms before that,
\begin{equation}
 \boxed{N=\lfloor 2\rho\rfloor=2\rho+\alpha,\qquad \alpha\in(-1,0].}
 \label{eq:coefficient-optimal-cutoff}
\end{equation}
Optimal truncation of Eq.~\eqref{eq:constructed-Airy-series} provides an accurate numerical approximation across most of the complex plane, but is also puzzling mathematically.
First, it is not obvious why abruptly discarding an infinite divergent tail yields high accuracy, or what role that discarded tail plays in the exact solution.
Second, the apparent jump in the constants $C_\pm$ across Stokes lines is still not explained, at least not by the algebraic-order expansion in this section, where the two modes are completely decoupled.
In terms of scales, this first RG stage stays purely at algebraic orders: it controls all algebraic orders $\Order(\rho^{-n})$ up to optimal truncation, where the omitted tail leaves an $\Order(\e^{-2\rho})$ residual that decoupled algebraic RG cannot resolve.
Today, after generations of study, the Stokes phenomenon in the linear Airy equation is well understood, and we know that the divergent tail and the coefficient switching are closely related.
In the following sections, we show how the analysis of Stokes geometry can also be streamlined by perturbative RG.

\section{RG from the truncation residual: tracking Stokes coefficients across the complex plane}
\label{sec:residual-RG}

To resolve the puzzles in the Stokes phenomenon, Berry and Olde Daalhuis et al.\ start from the optimally truncated series, and attempt to smooth the multiplier in front of the subdominant mode across Stokes lines~\cite{berry1988victorian,berry1989uniform,olde1995stokes}.
We also adopt the truncated series as our basis, and apply perturbative RG to renormalize the Stokes coefficients across the complex plane.

\subsection{Truncated modes and their Stokes coefficients}
\label{sec:truncation-source}

We define the two optimally truncated modes from Eq.~\eqref{eq:constructed-Airy-series} as
\begin{align}
 D_N(z)&=\frac{z^{-1/4}\e^{-\zeta}}{2\sqrt\pi}
         \sum_{n=0}^{N-1}(-1)^nu_n\zeta^{-n},
 \label{eq:DN}\\
 S_N(z)&=\frac{z^{-1/4}\e^{\zeta}}{2\sqrt\pi}
         \sum_{n=0}^{N-1}u_n\zeta^{-n},
 \label{eq:SN}
\end{align}
with proper normalization such that $\Ai(z)\sim D_N(z)$ on $z>0$.
Using the truncated modes as a basis, we rewrite the exact solution as
\begin{equation}
 y(z)=C_D(z)D_N(z)+C_S(z)S_N(z),
 \label{eq:finite-mode-reconstruction}
\end{equation}
where the discarded tail is essentially absorbed into the Stokes coefficients $C_D(z)$ and $C_S(z)$.
This already feels like a renormalization procedure.
However, the truncated modes are no longer solutions to the Airy equation.
Applying the Airy operator $\widehat{\mathcal L}_A\equiv\dd^2/\dd z^2-z$ to $D_N$ and $S_N$ gives a residual, since Eq.~\eqref{eq:coefficient-derived-recurrence} cancels all interior terms $0\le n\le N-1$:
\begin{align}
 r_{D,N}\equiv\widehat{\mathcal L}_A D_N
 &=-\frac{N(-1)^Nu_N}{\sqrt\pi}
      z^{3/4}\e^{-\zeta}\zeta^{-N-1},
 \label{eq:dominant-residual}\\*
 r_{S,N}\equiv\widehat{\mathcal L}_A S_N
 &=\frac{Nu_N}{\sqrt\pi}
      z^{3/4}\e^{\zeta}\zeta^{-N-1}.
 \label{eq:subdominant-residual}
\end{align}
In the next subsection, we show that this residual acts as the source that couples the two modes across the complex plane.

\subsection{Truncation residual as perturbation}
\label{sec:residual-perturbation}

Because $D_N$ and $S_N$ are finite, well-behaved functions, we construct a perturbation problem using them as the zeroth-order solutions, and introduce the monic second-order linear operator $\widehat{\mathcal L}_N$ such that
\begin{equation}
 \widehat{\mathcal L}_ND_N=\widehat{\mathcal L}_NS_N=0,
 \label{eq:LN-annihilates-modes}
\end{equation}
and the perturbation is therefore $\widehat{\mathcal L}'\equiv\widehat{\mathcal L}_A-\widehat{\mathcal L}_N$.
We insert a bookkeeping parameter $\epsilon$ to monitor the order of expansion, and set $\epsilon=1$ later (formal justification in Appendix~\ref{app:perturbation-family}):
\begin{equation}
 (\widehat{\mathcal L}_N+\epsilon\widehat{\mathcal L}')y=0,
 \qquad y=y_0+\epsilon y_1+\cdots.
 \label{eq:perturbative-operator-split}
\end{equation}
By construction, we already have the zeroth-order solution
\begin{equation}
 y_0(z)=C_D^{(0)}D_N(z)+C_S^{(0)}S_N(z),
 \label{eq:zeroth-order-general-solution}
\end{equation}
with constant bare Stokes coefficients $C_D^{(0)}$ and $C_S^{(0)}$.
The first-order equation is then
\begin{equation}
 \widehat{\mathcal L}_Ny_1=-\widehat{\mathcal L}'y_0=-r_N^{(0)},
 \qquad
 r_N^{(0)}\equiv C_D^{(0)}r_{D,N}+C_S^{(0)}r_{S,N}.
 \label{eq:first-order-perturbative-equation}
\end{equation}
We solve Eq.~\eqref{eq:first-order-perturbative-equation} using the Green's function
\begin{equation}
 G_N(z,t)=\frac{D_N(t)S_N(z)-S_N(t)D_N(z)}{W_N(t)},
 \label{eq:reference-Green-kernel}
\end{equation}
where the Wronskian is $W_N\equiv D_NS_N'-D_N'S_N\ne 0$.
Therefore, the naive perturbation expansion is
\begin{align}
 y(z)={}&C_D^{(0)}D_N(z)+C_S^{(0)}S_N(z)
 \nonumber\\
 &+\epsilon D_N(z)\int_{z_0}^{z}\frac{S_N(t)r_N^{(0)}(t)}{W_N(t)}\,\dd t
 \nonumber\\
 &-\epsilon S_N(z)\int_{z_0}^{z}\frac{D_N(t)r_N^{(0)}(t)}{W_N(t)}\,\dd t
  +\Order(\epsilon^2).
 \label{eq:first-order-Green-solution}
\end{align}
Notice that the two integrals multiply $D_N(z)$ and $S_N(z)$ directly.
As $z$ moves away from $z_0$ across a Stokes line, the integral multiplying the subdominant mode grows by $\Order(1)$, causing a secular divergence relative to $y_0$ once that mode becomes dominant.

\subsection{Perturbative RG and the coupled amplitude equations}
\label{sec:amplitude-RG}

Following standard perturbative RG, we split each integral in Eq.~\eqref{eq:first-order-Green-solution} at an arbitrary point $\mu$, $\int_{z_0}^{z}=\int_{z_0}^{\mu}+\int_{\mu}^{z}$~\cite{chen1996renormalization}.
We absorb the secular divergence into renormalized Stokes coefficients $C_D(\mu)$ and $C_S(\mu)$ and obtain
\begin{align}
 y(z;\mu)={}&C_D(\mu)D_N(z)+C_S(\mu)S_N(z)
 \nonumber\\
 &+\epsilon D_N(z)\int_\mu^z
      \frac{S_N(t)r_N(t;\mu)}{W_N(t)}\,\dd t
 \nonumber\\
 &-\epsilon S_N(z)\int_\mu^z
      \frac{D_N(t)r_N(t;\mu)}{W_N(t)}\,\dd t
 +\Order(\epsilon^2),
 \label{eq:local-perturbative-RG-solution}
\end{align}
where $r_N(t;\mu)\equiv C_D(\mu)r_{D,N}(t)+C_S(\mu)r_{S,N}(t)$.
Imposing the invariance condition against the arbitrary point $\mu$, $\partial_\mu y(z;\mu)=0$ at fixed $z$, we obtain the first-order RG equations
\begin{equation}
 \frac{\dd C_D}{\dd\mu}
 =\epsilon\frac{S_N(\mu)}{W_N(\mu)}r_N(\mu;\mu),\quad
 \frac{\dd C_S}{\dd\mu}
 =-\epsilon\frac{D_N(\mu)}{W_N(\mu)}r_N(\mu;\mu).
 \label{eq:perturbative-amplitude-flow}
\end{equation}
Setting $\epsilon=1$ and $\mu=z$ recovers Eq.~\eqref{eq:finite-mode-reconstruction} and yields the coupled RG amplitude equation
\begin{equation}
 \boxed{
 \frac{\dd}{\dd z}\binom{C_D}{C_S}
 =\frac1{W_N}
 \begin{pmatrix}
 S_Nr_{D,N}&S_Nr_{S,N}\\
 -D_Nr_{D,N}&-D_Nr_{S,N}
 \end{pmatrix}\binom{C_D}{C_S}.}
 \label{eq:full-amplitude-equation}
\end{equation}
Notice that $\widehat{\mathcal L}'$ is a first-order operator and every correction $y_j(z;\mu)$ ($j\ge 1$) satisfies $y_j(\mu;\mu)=y_j'(\mu;\mu)=0$, so all $\Order(\epsilon^2)$ and higher terms vanish identically when differentiated at $z=\mu$.
Equation~\eqref{eq:full-amplitude-equation} therefore closes exactly at $\epsilon=1$, matching variation of parameters and preserving the exact Airy solution without approximation (see Appendix~\ref{app:variation-parameters}).

\subsection{Overview of Stokes geometry}
\label{sec:stokes-geometry}

\begin{figure*}[t]
 \includegraphics[width=0.68\textwidth]{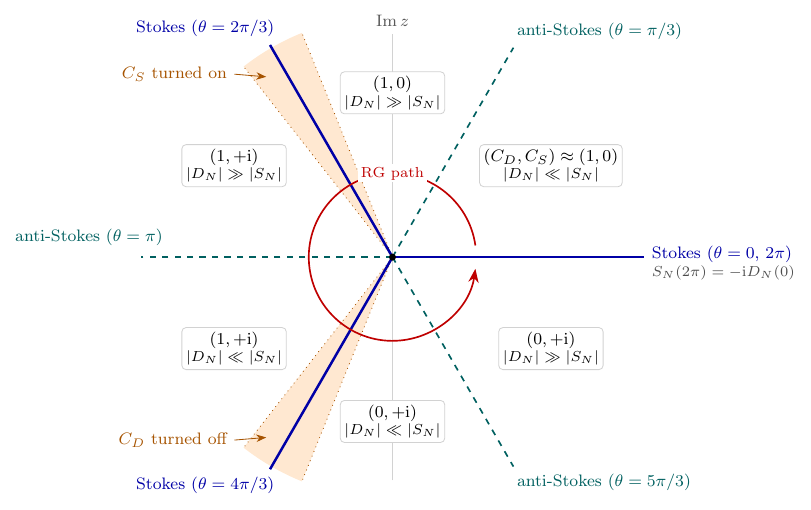}
 \caption{Schematic Stokes geometry of $\Ai(z)$ along a large-$\rho$ circle in the complex $z$-plane.
 Solid blue rays mark Stokes lines ($\theta=0,2\pi/3,4\pi/3$) and dashed green rays mark anti-Stokes lines ($\theta=\pi/3,\pi,5\pi/3$). The Stokes coefficients $(C_D,C_S)$ and the dominance of the basis modes ($|D_N|\ll|S_N|$ or $|D_N|\gg|S_N|$) are marked for each region.
 At $\theta=2\pi$, resetting the branch cut swaps the basis modes and we get back to the solution at $\theta=0$.}
 \label{fig:stokes-cartoon}
\end{figure*}

Equation~\eqref{eq:full-amplitude-equation} provides a uniform evolution equation for the Stokes coefficients across the complex plane.
Before we analyze or solve the amplitude equation, we first give a high-level overview of the Stokes phenomenon to build physical and geometrical intuition.
As sketched in Fig.~\ref{fig:stokes-cartoon}, the complex plane is divided by two sets of rays.
\textit{Stokes lines} are defined when $\zeta$ is real, where the size difference between $|\e^{-\zeta}|$ and $|\e^{\zeta}|$ is maximal, so the dominance of the two basis modes, $D_N\propto\e^{-\zeta}$ and $S_N\propto\e^{\zeta}$, is clearly separated.
\textit{Anti-Stokes lines}, in contrast, are defined when $\zeta$ is imaginary, so the two exponential factors have the same size and the modes exchange dominance.
Together, with $z=|z|\e^{\ii\theta}$ and $\zeta=\frac{2}{3}|z|^{3/2}\e^{3\ii\theta/2}$, this gives
\begin{equation}
 \begin{aligned}
  \text{Stokes lines:}\quad &\theta=\frac{2\pi n}{3},\\
  \text{anti-Stokes lines:}\quad &\theta=\frac{2\pi n+\pi}{3},
 \end{aligned}
 \qquad n\in\mathbb{Z}.
 \label{eq:stokes-antistokes-rays}
\end{equation}
Whether a mode is present in the leading order solution is determined jointly by the dominance of the basis modes and the size of their Stokes coefficients.
The Stokes coefficients stay nearly constant everywhere, except near the Stokes lines, where the coefficient of the subdominant mode is turned on or off if the dominant mode is present.

Let us travel counterclockwise along a large-radius circle in Fig.~\ref{fig:stokes-cartoon}, starting on the positive real axis.
Between $\theta=0$ and $2\pi/3$, $C_D\approx 1$ and $C_S \approx 0$, so only the decaying mode $D_N$ is present, regardless of the relative size of the basis modes.
Across the Stokes line $2\pi/3$, $C_S$ is turned on to $+\ii$ while $C_D$ stays at $1$.
However, if we only look at the leading behavior, we still only see the mode $D_N$, because $|D_N|\gg|S_N|$ here.
The mode $S_N$ does not appear at leading order until we cross the anti-Stokes line at $\pi$, where the two basis modes reach equal magnitude and exchange dominance afterward, effectively creating a delayed amplification of the coefficient switch from $2\pi/3$.
Similarly, $C_D$ is turned off across the Stokes line at $4\pi/3$, so only the mode $S_N$ stays present throughout the rest of the lower half-plane.
Finally, at $\theta=2\pi$, no coefficient switching occurs because the current dominant basis mode $D_N$ is not present.
Note that we take a branch cut at $\theta=2\pi$ for the fractional powers $z^{-1/4}$ and $\zeta=\frac{2}{3}z^{3/2}$, which swaps the two basis modes and flips us back to the same solution at $\theta=0$.

We verify this schematic picture by solving Eq.~\eqref{eq:full-amplitude-equation} numerically, initialized with $\Ai(z)$ on the positive real axis (numerical details in Appendix~\ref{app:amplitude-numerics}).
In Fig.~\ref{fig:global-rg-flow}, subplots (a) and (b) confirm the switching of Stokes coefficients across the Stokes lines $2\pi/3$ and $4\pi/3$. The switching is indeed smooth and the transition layer sharpens as $\rho$ grows, which we will address in Section~\ref{sec:angular-hierarchy}.
Meanwhile, subplots (c) and (d) show the dominance of each basis mode on the same domain.
Together in subplot (e), the leading-order approximation is $C_D D_N$ in the upper half-plane and $C_S S_N$ in the lower half-plane, while both modes coexist on the anti-Stokes line $\pi$, i.e., the negative real axis, just as observed by Stokes.

\begin{figure*}[t]
 \includegraphics[width=0.75\textwidth]{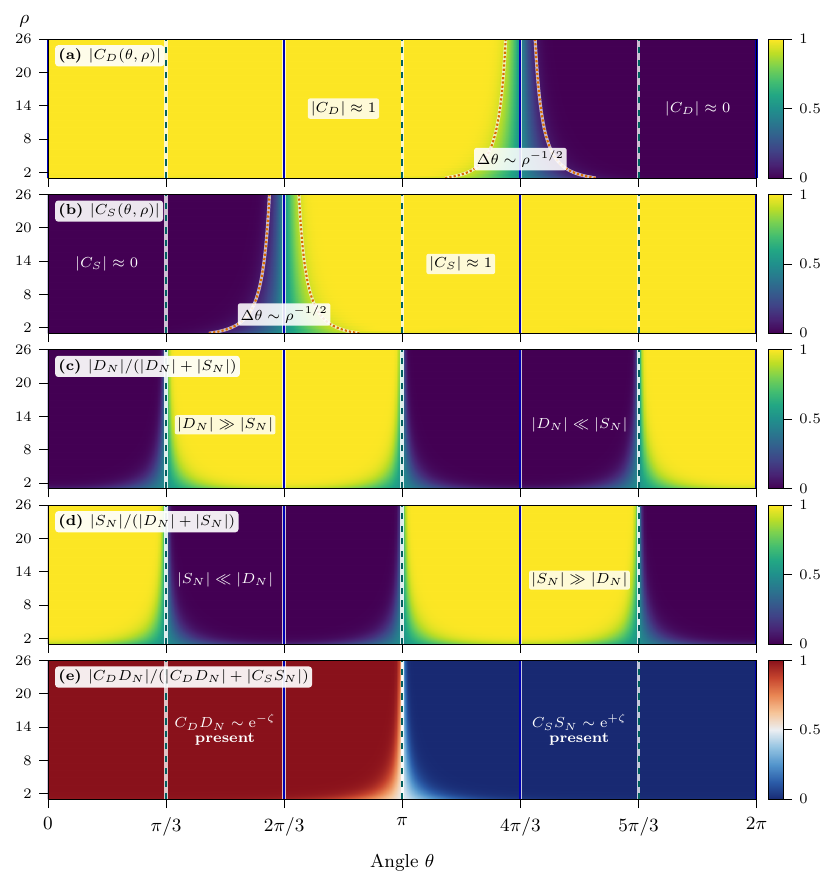}
 \caption{Numerical solution to the RG amplitude equation~\eqref{eq:full-amplitude-equation}, initialized with $\Ai(z)$ on the positive real axis and solved on the domain $\theta\in[0,2\pi]$ and $\rho\in[1,26]$ at optimal truncation $N=\lfloor 2\rho\rfloor$.
 Solid blue lines mark Stokes lines, and dashed green lines mark anti-Stokes lines.
 (a,b)~Sizes of the Stokes coefficients $C_D$ and $C_S$ exhibit smooth switching at $\theta=4\pi/3$ and $\theta=2\pi/3$, respectively.
 (c,d)~Relative sizes of the basis modes $D_N$ and $S_N$ show the exchange of dominance across the anti-Stokes lines $\theta=\pi/3,\pi,5\pi/3$.
 (e)~Combined mode weight confirms the leading solution is $C_D D_N$ in the upper half-plane and $C_S S_N$ in the lower half-plane, while both coexist at $\theta=\pi$.}
 \label{fig:global-rg-flow}
\end{figure*}

\subsection{Angular asymptotics and smoothing of the Stokes discontinuity}
\label{sec:angular-hierarchy}

We now return to the RG amplitude equation~\eqref{eq:full-amplitude-equation} to analyze the structure seen in Fig.~\ref{fig:global-rg-flow}: why do the Stokes coefficients switch only near Stokes lines, and what governs the sharpness and profile of the transition layer as $\rho$ grows?
Noticing the symmetry in Stokes geometry, we fix $\rho$ at a large radius and investigate the angular asymptotics next.
Substituting $z=(3\rho/2)^{2/3}\e^{\ii\theta}$, $\zeta=\rho\e^{3\ii\theta/2}$, and $\dd z/\dd\theta=\ii z$ into Eq.~\eqref{eq:full-amplitude-equation}, we obtain its angular form
\begin{equation}
 \frac{\dd}{\dd\theta}\binom{C_D}{C_S}
 =\cM(\theta)\binom{C_D}{C_S},
 \label{eq:angular-amplitude-components}
\end{equation}
where the coupling matrix is
\begin{widetext}
\begin{gather}
 \cM(\theta)\equiv\begin{pmatrix}a&b\\g&d\end{pmatrix}
 \equiv\frac{3\ii Nu_N\rho^{-N}\e^{-3\ii N\theta/2}}{4\pi W_N}
 \begin{pmatrix}
 -(-1)^NP_S&\e^{2\rho\e^{3\ii\theta/2}}P_S\\
 (-1)^N\e^{-2\rho\e^{3\ii\theta/2}}P_D&-P_D
 \end{pmatrix},
 \label{eq:exact-angular-matrix}\\
 P_D\equiv\sum_{n=0}^{N-1}(-1)^nu_n\rho^{-n}\e^{-3\ii n\theta/2},
 \qquad
 P_S\equiv\sum_{n=0}^{N-1}u_n\rho^{-n}\e^{-3\ii n\theta/2}.
 \label{eq:angular-finite-sums}
\end{gather}
\end{widetext}
For $\rho\gg 1$ and $N=2\rho+\alpha$, we first look at the leading-order behavior in $\cM(\theta)$,
\begin{equation}
 \begin{aligned}
  Nu_N\rho^{-N}&=\sqrt{\frac{\rho}{\pi}}\,\e^{-2\rho}\bigl[1+\Order(\rho^{-1})\bigr],\\
  W_N&=\frac{1}{2\pi}+\Order(\rho^{-1/2}\e^{-2\rho}),\\
  P_D&=1+\Order(\rho^{-1}),\\
  P_S&=1+\Order(\rho^{-1}),
 \end{aligned}
 \label{eq:leading-angular-factors}
\end{equation}
which together give
\begin{equation}
 \begin{aligned}
 a&\sim -\frac{3\ii}{2}(-1)^N\sqrt{\frac{\rho}{\pi}}\,\e^{-2\rho-3\ii N\theta/2},\\
 b&\sim \frac{3\ii}{2}\sqrt{\frac{\rho}{\pi}}\,\e^{-2\rho(1-\e^{3\ii\theta/2})-3\ii N\theta/2},\\
 g&\sim \frac{3\ii}{2}(-1)^N\sqrt{\frac{\rho}{\pi}}\,\e^{-2\rho(1+\e^{3\ii\theta/2})-3\ii N\theta/2},\\
 d&\sim -\frac{3\ii}{2}\sqrt{\frac{\rho}{\pi}}\,\e^{-2\rho-3\ii N\theta/2}.
 \end{aligned}
 \label{eq:angular-elements-asymptotic}
\end{equation}
By multiplying with the state vector, the leading scale of each driving term in the angular amplitude equation~\eqref{eq:angular-amplitude-components} is obtained and summarized in Table~\ref{tab:angular-coupling-orders}.

\begin{table*}[t]
 \caption{Leading scale of each driving term in the angular amplitude equation~\eqref{eq:angular-amplitude-components}.}
 \label{tab:angular-coupling-orders}
 \begin{minipage}{0.64\textwidth}
 \begin{ruledtabular}
 \begin{tabular}{lll}
 Coupling type & Driving term & Scale\\
 \colrule
 Self-driving ($C_D\to C_D$)
   & $aC_D$
   & $\sqrt{\rho}\,\e^{-2\rho}|C_D|$\\
 Cross-coupling ($C_S\to C_D$)
   & $bC_S$
   & $\sqrt{\rho}\,\e^{-2\rho[1-\cos(3\theta/2)]}|C_S|$\\
 Cross-coupling ($C_D\to C_S$)
   & $gC_D$
   & $\sqrt{\rho}\,\e^{-2\rho[1+\cos(3\theta/2)]}|C_D|$\\
 Self-driving ($C_S\to C_S$)
   & $dC_S$
   & $\sqrt{\rho}\,\e^{-2\rho}|C_S|$\\
 \end{tabular}
 \end{ruledtabular}
 \end{minipage}
\end{table*}

Here, the self-driving terms stay exponentially small everywhere, and similarly for the cross-coupling terms except near the Stokes lines, which explains why the Stokes coefficients stay nearly constant most of the time.
For example, near the Stokes line $\theta_s=2\pi/3$, $a,d=\Order(\sqrt{\rho}\,\e^{-2\rho})$ and $b=\Order(\sqrt{\rho}\,\e^{-4\rho})$ are exponentially negligible, but the factor inside the exponential of $g$ satisfies
\begin{equation}
 1+\cos\!\left(\frac{3\theta}{2}\right)\sim\frac{9}{8}(\theta-\theta_s)^2
 \qquad\text{as }\theta\to\theta_s.
 \label{eq:stokes-exponent-quadratic}
\end{equation}
Then $g$ is no longer exponentially small once $\delta\equiv\theta-\theta_s$ reaches $\Order(\rho^{-1/2})$.
Physically, this indicates a sharp phase localization, where the cross-coupling turns on only near specific angles: indeed a smooth boundary layer with thickness $\delta\sim\rho^{-1/2}$, recovered on both sides of the Stokes line without asymptotic matching~\cite{olde1995stokes}.

With only $g$ left in the exponential hierarchy, we examine the incoming Stokes coefficients before entering the boundary layer.
Starting from $\Ai(z)$ at $\theta=0$, the incoming data are $C_D=1+\Order(\rho^{-1/2}\e^{-2\rho})$ and $C_S=\Order(\rho^{-1/2}\e^{-2\rho})$, where the exponential smallness of the corrections follows from Eq.~\eqref{eq:leading-angular-factors}.
Defining the rescaled boundary-layer coordinate
\begin{equation}
 X\equiv\frac{3}{2}\sqrt{\rho}\,(\theta-\theta_s)=\frac{3}{2}\sqrt{\rho}\,\delta\sim\Order(1),
 \label{eq:boundary-layer-coordinate}
\end{equation}
the angular amplitude equation~\eqref{eq:angular-amplitude-components} is reduced to
\begin{widetext}
\begin{align}
 \frac{\dd C_S}{\dd X}
 &=\frac{2}{3\sqrt{\rho}}\,g+\Order(\e^{-2\rho})
 \nonumber\\
 &=\frac{\ii}{\sqrt{\pi}}\cdot
   \underbrace{\vphantom{\sqrt{\frac{\pi}{\rho}}\left[\frac{X}{\sqrt{\rho}}\right]}\sqrt{\frac{\pi}{\rho}}\,Nu_N\rho^{-N}\e^{2\rho}}_{\equiv\,\mathcal{F}(\rho)}\cdot
   \underbrace{\vphantom{\sqrt{\frac{\pi}{\rho}}\left[\frac{X}{\sqrt{\rho}}\right]}\frac{P_D}{2\pi W_N}}_{\equiv\,\mathcal{P}(\rho,X)}\cdot
   \underbrace{\vphantom{\sqrt{\frac{\pi}{\rho}}\left[\frac{X}{\sqrt{\rho}}\right]}\exp\!\left[2\rho\bigl(\e^{\ii X/\sqrt{\rho}}-1\bigr)-\ii(2\rho+\alpha)\frac{X}{\sqrt{\rho}}\right]}_{\equiv\,\mathcal{K}(\rho,X)}
   +\Order(\e^{-2\rho}),
 \label{eq:decomposed-rate}
\end{align}
where we break the RHS into three dimensionless factors: the pure-$\rho$ factorial prefactor $\mathcal{F}(\rho)$, the mode-projection factor $\mathcal{P}(\rho,X)$, and the exponential phase factor $\mathcal{K}(\rho,X)$.
Note that in Eq.~\eqref{eq:decomposed-rate} we only discard exponentially small contributions, while making no algebraic expansion yet.
Because the RHS no longer depends on $C_D$ or $C_S$, integrating Eq.~\eqref{eq:decomposed-rate} gives a closed integral formula for the transition profile up to the order of $\Order(\e^{-2\rho})$,
\begin{equation}
 C_{S,N}(X;\rho)
 =C_{S,N}(X_0;\rho)+\frac{\ii}{\sqrt{\pi}}\,\mathcal{F}(\rho)
   \int_{X_0}^{X}\mathcal{P}(\rho,s)\,\mathcal{K}(\rho,s)\,\dd s
   +\Order(\e^{-2\rho}),
 \label{eq:reduced-integral}
\end{equation}
uniform before and after the boundary layer, obtained without any matching.

If we want an elementary closed-form profile expression, one way is to expand Eq.~\eqref{eq:reduced-integral} in powers of $1/\sqrt{\rho}\ll 1$.
Using Stirling's formula in $\mathcal{F}$ and a saddle-point expansion in $\mathcal{K}$, we obtain
\begin{align}
 \mathcal{F}(\rho)
 &=1+\frac{1}{\rho}\left(\frac{\alpha^2+\alpha}{4}-\frac{1}{36}\right)+\Order(\rho^{-2}),
 \label{eq:finite-rho-late-factor}\\
 \mathcal{P}(\rho,X)
 &=1+\frac{5}{72\rho}-\frac{5\ii X}{72\rho^{3/2}}+\Order(\rho^{-2}),
 \label{eq:angular-mode-expansions}\\
 \mathcal{K}(\rho,X)
 &=\e^{-X^2}\left[1-\frac{\ii}{\sqrt{\rho}}\left(\alpha X+\frac{1}{3}X^3\right)
   +\frac{1}{\rho}\left(\frac{1}{12}X^4-\frac{1}{2}\Bigl(\alpha X+\frac{1}{3}X^3\Bigr)^2\right)
   +\Order(\rho^{-3/2})\right].
 \label{eq:kernel-expanded}
\end{align}

Plugging back into Eq.~\eqref{eq:reduced-integral}, integrating from incoming data and using the saddle-point expansion~\cite{bender1999advanced}, we obtain the transition profile
\begin{align}
 C_{S,N}(X;\rho)
 ={}&\frac{\ii}{2}\bigl[1+\erf(X)\bigr]
 -\frac{\e^{-X^2}}{2\sqrt{\pi\rho}}
       \left(\alpha+\frac13+\frac13X^2\right)
 \nonumber\\
 &+\frac{\ii X\e^{-X^2}}{\sqrt{\pi}\,\rho}
       \left[\frac1{24}+\frac{\alpha+\alpha^2}{4}
       +\left(\frac1{36}+\frac{\alpha}{6}\right)X^2
       +\frac1{36}X^4\right]
       +\Order(\rho^{-3/2}),
 \label{eq:reference-point-finite-rho-profile}
\end{align}
where the leading order immediately recovers Berry's universal error-function smoothing~\cite{berry1989uniform}, and the higher-order $\rho$ corrections agree with Olver's uniform expansion per our convention~\cite{olver1990stokes}.
\end{widetext}

\begin{figure*}[t]
 \includegraphics[width=0.75\textwidth]{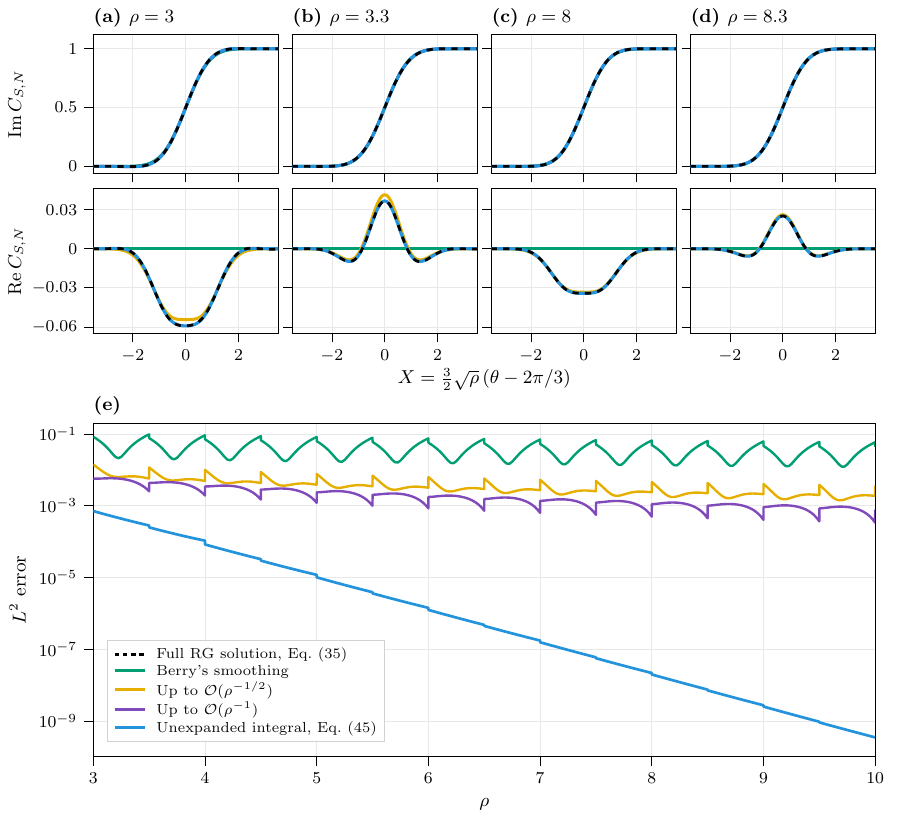}
 \caption{Comparison of boundary-layer approximations across $\theta_s=2\pi/3$ at optimal truncation $N=\lfloor 2\rho\rfloor$, benchmarked against the full amplitude equation~\eqref{eq:full-amplitude-equation}.
 (a--d)~Transition profiles of $\operatorname{Im}C_{S,N}$ and $\operatorname{Re}C_{S,N}$ at $\rho=3,3.3$ ($N=6$) and $\rho=8,8.3$ ($N=16$).
 We compare the unexpanded integral of the dominant angular coupling $g$ in Eq.~\eqref{eq:reduced-integral} with successive orders of its algebraic expansion in Eq.~\eqref{eq:reference-point-finite-rho-profile}.
 (e)~$L^2$ error relative to Eq.~\eqref{eq:full-amplitude-equation} on $X\in[-3.5,3.5]$ for $\rho\in[3,10]$.}
 \label{fig:boundary-layer-verification}
\end{figure*}

Figure~\ref{fig:boundary-layer-verification} compares these levels of approximation against numerical integration of the full amplitude equation~\eqref{eq:full-amplitude-equation}.
In subplots (a--d), the leading error function already captures the switching of $\operatorname{Im}C_{S,N}$, while adding finite-$\rho$ corrections captures $\operatorname{Re}C_{S,N}$ and approaches the full solution rapidly as $\rho$ grows.
Subplot (e) shows that keeping higher orders in the finite-$\rho$ expansion reduces the error algebraically in powers of $1/\sqrt{\rho}$, while numerically evaluating the unexpanded integral~\eqref{eq:reduced-integral} reaches $\Order(\e^{-2\rho})$ accuracy as expected.
Improving beyond $\Order(\e^{-2\rho})$ requires restoring the exponentially small couplings neglected in Eq.~\eqref{eq:decomposed-rate}, which we carry out in Section~\ref{sec:feedback-RG}.

\subsection{Recovering hyperasymptotics from the RG amplitude equation}
\label{sec:terminant-remainder}

We now examine the discarded tails after optimal truncation, whose successive re-expansion forms the basis of hyperasymptotics~\cite{berryhowls1990hyperasymptotics}.
We show that the same RG amplitude equation~\eqref{eq:full-amplitude-equation} that gives rise to Stokes smoothing can also recover the hyperasymptotic expansion, another classical result in this subject, simply by changing how we approximate it.

Denoting the remainders of the two basis modes by $R_{D,N}$ and $R_{S,N}$, we can write the exact solution as
\begin{equation}
 \begin{aligned}
 y(z)&=C_D^{(0)}\bigl(D_N+R_{D,N}\bigr)+C_S^{(0)}\bigl(S_N+R_{S,N}\bigr)\\
 &=C_D(z)D_N(z)+C_S(z)S_N(z). 
 \end{aligned}
 \label{eq:two-mode-remainder-renormalization}
\end{equation}
This clearly shows renormalizing the Stokes coefficients absorbs the remainders and couples their evolution.

We now retain the full coupling matrix and instead approximate the amplitude vector on the RHS of Eq.~\eqref{eq:full-amplitude-equation} by holding the amplitudes at their bare values.
We normalize the two modes at infinity along $\arg z=0$ and $\arg z=2\pi/3$, respectively, and integrate inward in $z$-space at fixed $N=\lfloor2\rho\rfloor$.
To leading algebraic order, setting $P_D=P_S=2\pi W_N=1$ gives
\begin{widetext}
\begin{equation}
 \binom{C_D(z)}{C_S(z)}
 \approx
 \begin{pmatrix}
  1+(-1)^Nu_N\zeta^{-N} & -(-1)^NNu_N2^N\Gamma(-N,-2\zeta)\\
  -(-1)^NNu_N2^N\Gamma(-N,2\zeta) & 1+u_N\zeta^{-N}
 \end{pmatrix}
 \binom{C_D^{(0)}}{C_S^{(0)}},
 \label{eq:leading-CD-CS-integrals}
\end{equation}
\end{widetext}
where $\Gamma(a,w)$ is the upper incomplete gamma function.
Substituting Eq.~\eqref{eq:leading-CD-CS-integrals} into Eq.~\eqref{eq:two-mode-remainder-renormalization} gives the leading terminant contribution to each remainder.
More generally, retaining the full algebraic dependence of the coupling matrix gives the following expansions for the two remainders, valid for any fixed positive integer $m$ and $0\leq\arg z\leq2\pi/3$ (details in Appendix~\ref{app:born-terminants}),
\begin{widetext}
\begin{equation}
 \begin{aligned}
 R_{D,N}^{(1)}(z)
 &=\frac{z^{-1/4}\e^{-\zeta}}{2\sqrt\pi}
 \left[(-1)^N\sum_{k=0}^{m-1}\frac{(-1)^ku_k}{\zeta^k}G_{N-k}(2\zeta)
 +\Order(\rho^{-m}\e^{-2\rho})\right],\\
 R_{S,N}^{(1)}(z)
 &=\frac{z^{-1/4}\e^{\zeta}}{2\sqrt\pi}
 \left[(-1)^N\sum_{k=0}^{m-1}\frac{u_k}{\zeta^k}G_{N-k}(-2\zeta)
 +\Order(\rho^{-m}\e^{-2\rho})\right],
 \end{aligned}
 \label{eq:two-mode-terminants}
\end{equation}
\end{widetext}
where $G_p(w)\equiv\e^w\Gamma(p)\Gamma(1-p,w)/(2\pi)$ is the rescaled terminant~\cite{dingle1973asymptotic,NIST:DLMF}.
For $\Ai(z)$, setting $C_D^{(0)}=1$ and $C_S^{(0)}=0$ recovers the classical exponentially improved Airy expansion~\cite{NIST:DLMF}.
Here our definition of the remainder includes the leading prefactor, i.e., $R_{D,N}=z^{-1/4}\e^{-\zeta}R_N/(2\sqrt\pi)$ in the notation of Ref.~\cite{NIST:DLMF}.

Note that the bare amplitude approximation here is only a detour to illustrate how the same RG amplitude equation~\eqref{eq:full-amplitude-equation} also recovers the first stage of hyperasymptotics.
Accessing higher exponential orders along these lines would require further iterations of the integral equation or successive re-expansions and optimal truncations of the remainder~\cite{berryhowls1990hyperasymptotics}. 
This procedure involves increasingly complicated nested integrals, and the Berry--Howls scheme eventually hits an estimated accuracy floor with leading exponential factor $\e^{-2\rho(1+2\ln 2)}$~\cite{berryhowls1990hyperasymptotics}.

Recall, however, that in the last section~\ref{sec:angular-hierarchy}, we have already identified all the exponential hierarchy among the coupling matrix in the RG amplitude equation~\eqref{eq:full-amplitude-equation}, and integrating the dominant angular coupling alone has given the Stokes transition profile to all algebraic orders.
In the next section, we therefore return to the full coupling matrix and exploit this exponential hierarchy, and apply RG once more to capture exponentially small terms to arbitrary order without re-expansion.

\section{RG on the coupling matrix}
\label{sec:feedback-RG}

In this section, we analyze the exponential hierarchy in the full coupling matrix of Eq.~\eqref{eq:angular-amplitude-components}.
We first split off the diagonal terms, which evolve each mode independently and integrate in closed form, and treat the off-diagonal transfer between the two modes as a perturbation to be resummed by RG.

\subsection{Expanding the evolution operator}
\label{sec:dyson-RG}

To count these transfers, we attach a bookkeeping parameter $\epsilon$ to the off-diagonal cross-coupling terms
\begin{equation}
 \frac{\dd}{\dd\theta}\binom{C_D}{C_S}
 =\underbrace{\begin{pmatrix}a&0\\0&d\end{pmatrix}}_{\cM_0}
 \binom{C_D}{C_S}
 +\epsilon\underbrace{\begin{pmatrix}0&b\\g&0\end{pmatrix}}_{\mathcal V}
 \binom{C_D}{C_S}.
 \label{eq:feedback-perturbation}
\end{equation}
Denoting $\bC=(C_D,C_S)^{\mathsf T}$, we have $\bC(\theta)=\mathcal U(\theta,\theta_0)\bC(\theta_0)$, where
\begin{equation}
 \mathcal U(\theta,\theta_0)=\mathcal T\exp\!\left[
 \int_{\theta_0}^{\theta}(\cM_0+\epsilon\mathcal V)\,\dd\phi\right]
 \label{eq:path-ordered-evolution}
\end{equation}
and $\mathcal T$ orders the matrices with the larger angles to the left.
Expanding $\mathcal U=\mathcal U_0+\epsilon\mathcal U_1+\cdots$, the zeroth-order operator evolves the two modes independently, while the first-order term captures a single transfer between modes at an intermediate angle $\phi$:
\begin{equation}
 \begin{aligned}
 \mathcal U_0(\theta,\theta_0)&=\exp\!\left[\int_{\theta_0}^{\theta}\cM_0(\phi)\,\dd\phi\right],\\
 \mathcal U_1(\theta,\theta_0)&=\int_{\theta_0}^{\theta}
 \mathcal U_0(\theta,\phi)\mathcal V(\phi)
 \mathcal U_0(\phi,\theta_0)\,\dd\phi .
 \end{aligned}
 \label{eq:feedback-dyson-terms}
\end{equation}

Before applying RG, notice that we can already improve on Section~\ref{sec:angular-hierarchy} simply by keeping the diagonal couplings $a$ and $d$ alongside $g$ while neglecting only $b$.
Because setting $b=0$ prevents amplitude from transferring back from $S$ to $D$, $C_D$ evolves independently and $C_S$ follows by a single quadrature, which means the expansion terminates cleanly after one transfer.
Across the Stokes transition near $\theta_s=2\pi/3$, the integrals of $|a|$ and $|d|$ are $\Order(\e^{-2\rho})$, while that of $|b|$ is only $\Order(\e^{-4\rho})$.
Thus, for the same bounded incoming data, this lower-triangular approximation improves on Eq.~\eqref{eq:reduced-integral} by an exponential factor,
\begin{equation}
 \bC(\theta)=\left.(\mathcal U_0+\mathcal U_1)\right|_{b=0}
 \bC(\theta_0)+\Order(\e^{-4\rho}).
 \label{eq:feedback-reference}
\end{equation}
Restoring $b$ allows amplitude transferred from $D$ to $S$ to return to $D$.
Even though the first transfer can be of order unity, each return involves the exponentially small coupling $b$.

\subsection{Renormalizing both Stokes coefficients}
\label{sec:recursive-amplitude-RG}

Following the same RG procedure as in Section~\ref{sec:amplitude-RG}, we split the evolution at an arbitrary angle $\mu$ between $\theta_0$ and $\theta$~\cite{chen1996renormalization}.
We keep the first two terms in Eq.~\eqref{eq:feedback-dyson-terms} explicitly and absorb all higher transfers up to $\mu$ into a renormalization matrix $Z(\mu)$ acting on both Stokes coefficients simultaneously,
\begin{equation}
 \mathcal U(\theta,\theta_0)=\mathcal U(\theta,\mu)
 [\mathcal U_0(\mu)+\epsilon\mathcal U_1(\mu)]Z(\mu),
 \label{eq:feedback-renormalization}
\end{equation}
where $Z(\theta_0)=I$ and we suppress the lower limit $\theta_0$ in $\mathcal U_0$ and $\mathcal U_1$.

Imposing the RG invariance condition $\partial_\mu\mathcal U(\theta,\theta_0)=0$ at $\mu=\theta$ gives
\begin{equation}
 (\mathcal U_0+\epsilon\mathcal U_1)\frac{\dd Z}{\dd\theta}=\epsilon^2\mathcal V\mathcal U_1 Z .
 \label{eq:feedback-cancellation}
\end{equation}
Setting $\epsilon=1$, we have $\bC(\theta)=(\mathcal U_0+\mathcal U_1)Z(\theta)\bC(\theta_0)$, where $Z$ satisfies the exact RG equation
\begin{equation}
 \boxed{\frac{\dd Z}{\dd\theta}
 =(\mathcal U_0+\mathcal U_1)^{-1}\mathcal V\mathcal U_1 Z
 \equiv\begin{pmatrix}a_1&b_1\\g_1&d_1\end{pmatrix}Z .}
 \label{eq:feedback-normalization-RG}
\end{equation}

Notice that the two transfers in $\mathcal V\mathcal U_1$ bring a contribution back to itself, making $\mathcal V\mathcal U_1$ strictly diagonal.
Therefore, any remaining coupling between modes involves at least three transfers.
Inverting the matrix in Eq.~\eqref{eq:feedback-normalization-RG} gives the new off-diagonal couplings explicitly,
\begin{equation}
 b_1=\frac{-g(\mathcal U_1)_{DS}^2}{\det(\mathcal U_0+\mathcal U_1)},\qquad
 g_1=\frac{-b(\mathcal U_1)_{SD}^2}{\det(\mathcal U_0+\mathcal U_1)} .
 \label{eq:feedback-off-diagonal}
\end{equation}
Across the Stokes layer, the forward transfer $(\mathcal U_1)_{SD}$ (from $D$ to $S$) is $\Order(1)$ while the reverse transfer $(\mathcal U_1)_{DS}$ is $\Order(\e^{-4\rho})$, so the integrated magnitudes of the four matrix entries drop from
\begin{equation}
 \begin{pmatrix}
 \Order(\e^{-2\rho})&\Order(\e^{-4\rho})\\
 \Order(1)&\Order(\e^{-2\rho})
 \end{pmatrix}
 \xrightarrow{\mathrm{RG}}
 \begin{pmatrix}
 \Order(\e^{-4\rho})&\Order(\e^{-8\rho})\\
 \Order(\e^{-4\rho})&\Order(\e^{-4\rho})
 \end{pmatrix}.
 \label{eq:feedback-first-orders}
\end{equation}
In this way, the $\Order(1)$ transfer driving the Stokes switch is completely absorbed into $\mathcal U_1$, leaving us with the exact same form of amplitude equation~\eqref{eq:angular-amplitude-components}, but now with exponentially weaker couplings.

\subsection{Successive RG calculations in the Stokes layer}
\label{sec:iterated-RG}

Neglecting the weaker off-diagonal coupling $b_1$ in Eq.~\eqref{eq:feedback-normalization-RG} already reduces the error in both Stokes coefficients from $\Order(\e^{-4\rho})$ to $\Order(\e^{-8\rho})$.
Because the RG equation retains the same form, we can apply the same renormalization step repeatedly, building the evolution operator as a product of single-transfer factors and neglecting the weakest off-diagonal coupling at the final step $j$.
Unlike an ordinary perturbative expansion, where each order gains only one factor of $\e^{-4\rho}$, each new off-diagonal coupling in Eq.~\eqref{eq:feedback-off-diagonal} is cubic in the previous couplings, so the exponential suppression triples at every step.

After $j$ RG steps, the error across the Stokes layer scales uniformly as (Appendix~\ref{app:feedback-convergence})
\begin{equation}
 \boxed{\Delta C_D,\Delta C_S
 =\Order\!\left(\e^{-2(3^j+1)\rho}\right).}
 \label{eq:feedback-layer-error}
\end{equation}
All of these higher exponential orders are reached with the same fixed $N$ terms of the original Airy expansion, without re-expanding the remainder.

\subsection{From one Stokes line to the next}
\label{sec:angular-feedback}

Because our RG step treats both off-diagonal couplings symmetrically without discriminating between $D$ and $S$, the exact same RG equation~\eqref{eq:feedback-normalization-RG} applies uniformly across all Stokes and anti-Stokes lines around the entire circle.
The only care needed between neighboring Stokes lines is choosing the integration basepoints in Eq.~\eqref{eq:feedback-dyson-terms} so that the residual feedback stays exponentially small across the whole arc.
On $0\leq\theta\leq2\pi/3$, for example, $b$ transfers amplitude from $S$ to $D$ near $0$ and $g$ transfers it back near $2\pi/3$, so the round-trip $S\to D\to S$ can reach $\Order(1)$, whereas the reverse sequence $D\to S\to D$ stays exponentially small.

Integrating $g$ forward from $0$ and $b$ backward from $2\pi/3$ leaves the RG equation~\eqref{eq:feedback-normalization-RG} unchanged while ensuring that every feedback product in $\mathcal V\mathcal U_1$ evaluates $g$ before $b$ and remains exponentially small across the entire arc.
Retaining both off-diagonal couplings through $j$ RG steps and integrating only the diagonal terms at the last stage yields the uniform product approximation on $[0,2\pi/3]$,
\begin{equation}
 \begin{aligned}
 \mathcal U^{[j]}(\theta)
 &=\biggl[\prod_{k=0}^{j-1}
 (\mathcal U_0^{[k]}+\mathcal U_1^{[k]})\biggr]\mathcal U_0^{[j]},\\
 \bC^{[j]}(\theta)
 &=\mathcal U^{[j]}(\theta)
 [\mathcal U^{[j]}(\theta_0)]^{-1}\bC(\theta_0),
 \end{aligned}
 \label{eq:feedback-uniform-solution}
\end{equation}
where normalizing at $\theta_0=0$ automatically supplies the initial $S\to D$ transfer near $0$ so that the forward integral of $g$ includes the $\Order(1)$ return $S\to D\to S$.
On each subsequent arc, $b$ and $g$ swap dominance, so reversing the integration directions at each Stokes line extends Eq.~\eqref{eq:feedback-uniform-solution} uniformly around the entire circle $0\leq\theta\leq2\pi$, converging at rate $\Order(\e^{-2(3^j-1)\rho})$ for fixed $j\geq1$ (Appendix~\ref{app:feedback-convergence}).

\subsection{Connection to Borel resummation and resurgence}
\label{sec:resurgence-connection}

Finally, we connect our smooth physical-space RG evolution to Borel--\'Ecalle resurgence.
In resurgence, the two lateral Borel sums of the dominant mode at $\theta_s=2\pi/3$ differ by $\ii$ times the subdominant mode (Appendix~\ref{app:ecalle-amplitudes})~\cite{ecalle1981fonctions}.
To represent the same solution on crossing this line counterclockwise, the coefficients must change according to
\begin{equation}
 \binom{c_D^+}{c_S^+}
 =\begin{pmatrix}1&0\\\ii&1\end{pmatrix}
 \binom{c_D^-}{c_S^-}.
 \label{eq:RG-resurgent-Stokes-map}
\end{equation}
In Eq.~\eqref{eq:angular-amplitude-components}, only $g$ survives integration across the shrinking layer as $\rho\to\infty$.
For fixed angles $\theta_-<\theta_s<\theta_+$ near the Stokes line, Eq.~\eqref{eq:decomposed-rate} gives
\begin{equation}
 \lim_{\rho\to\infty}\int_{\theta_-}^{\theta_+}g(\theta)\,\dd\theta
 =\frac{\ii}{\sqrt\pi}\int_{-\infty}^{\infty}\e^{-X^2}\,\dd X=\ii .
 \label{eq:feedback-integrated-jump}
\end{equation}
In this limit, $C_D$ stays unchanged while $C_S$ jumps by $\ii C_D$, so the discontinuous Stokes map~\eqref{eq:RG-resurgent-Stokes-map} already follows from the leading transition profile~\eqref{eq:reference-point-finite-rho-profile} in Section~\ref{sec:angular-hierarchy}.

Beyond the $\rho\to\infty$ limit, the third RG calculation also recovers the full Borel sum at finite radius.
For the same $\Ai$ normalization on the positive real axis and fixed, sufficiently large $\rho$, we find
\begin{equation}
 \lim_{j\to\infty}(C_D^{[j]}D_N+C_S^{[j]}S_N)
 =\mathcal D_-=\mathcal D_++\ii\mathcal S ,
 \label{eq:feedback-borel-limit}
\end{equation}
where $\mathcal D_\pm$ and $\mathcal S$ are the exact modes constructed in Appendix~\ref{app:ecalle-amplitudes}.
Here, the two approaches simply absorb the same remainder in different places: Borel resummation puts it into the modes themselves with piecewise-constant coefficients, whereas our RG representation absorbs it into the smoothly varying Stokes coefficients of the truncated modes.
Once we have the coupling matrix, successive RG steps reach higher exponential orders directly in physical space without computing further terms of the original expansion or locating singularities in the Borel plane.

\section{Conclusion and Discussion}
\label{sec:conclusion}

Using the Airy equation as a prototype, we have shown that perturbative RG extends naturally to asymptotics beyond all orders by virtue of its ability to generate asymptotic scales automatically, resum perturbative corrections efficiently, and construct systematically improvable uniform approximations.
The key to this framework extension starts with recognizing scale separations to formulate suitable perturbation problems, regardless of the physical origin of the singularity.
Once a perturbation problem is formulated, we invoke the self-correcting core of RG, which extracts the correct global behavior directly from the breakdown of naive perturbation, whether it arises from secular growth, factorial divergence or exponentially small feedback between modes.
Remarkably, in such intricate multiscale problems, the RG equation obtained at one stage often reveals further separations of scales through its systematic tracking of the order of each contribution across domains, naturally inviting another application of the same RG principle.
In the Airy example, we have applied this generalized RG framework at three distinct stages, but in principle, depending on the problem at hand, it may be applied as many times as new separations of scales emerge.

Each of our three RG calculations carries broader lessons beyond the linear Airy equation, as we further demonstrate in~\cite{zhu2026nonlinear}:

In the first RG calculation, we construct a perturbation problem from an $\epsilon$-free ODE by expanding around a large reference scale, from which RG directly generates the exponential phase modes, the $z^{-1/4}$ prefactor, and the algebraic series.
The ability of RG to generate its own asymptotic basis becomes particularly advantageous when the functional form of the expansion itself is difficult to anticipate, especially when the relative ordering of algebraic, logarithmic and exponential scales is unknown a priori, or no elementary closed form is available.

In the second RG calculation, treating the truncation residual as a perturbation gives exact coupled amplitude equations across the complex plane, closing at first order by linearity and thus coinciding with variation of parameters.
In certain nonlinear problems where variation of parameters no longer applies, perturbative RG still directly yields coupled nonlinear amplitude equations in which the amplitudes themselves shift mode frequencies, growth rates, or couplings.
Equally important, these amplitude equations organize all contributions by asymptotic scale without presuming the form of the transition, much as RG sorts relevant and irrelevant perturbations near a continuous phase transition regardless of the origin of non-analyticity.
With this structure, approximations applied to the RG equations remain systematic and controlled, yielding uniform approximations that stay accurate even at moderate parameters where the assumption of a narrow, well-separated boundary layer weakens.

In the third RG calculation, treating repeated transfers between modes as a perturbation and renormalizing both Stokes coefficients simultaneously maps the amplitude equation back onto itself with exponentially weaker couplings.
Iterating this RG step yields a super-exponentially convergent product expansion that reaches arbitrary exponential order at fixed truncation order $N$, and extends uniformly around the entire circle by exploiting the angular ordering of the couplings.
This recovers the full Borel-resummed solution without computing further asymptotic coefficients or analytically continuing the Borel transform.
Since the convergence of our resummation follows directly from the magnitude and ordering of the couplings in physical space, it may extend to problems where Borel summability cannot be established.

Conceptually, our results also show that optimal-truncation smoothing and Borel--\'Ecalle resurgence act as two ``renormalization schemes'' for the same solution.
Resurgence absorbs the discarded tail into Borel-integral modes with jumping constants, whereas the other keeps finite truncated modes in physical space with smooth Stokes coefficients.

While the physics of the rainbow fringes is well understood, the simplicity and clarity of our generalized perturbative RG framework may enable new physical predictions in systems with far more complicated Stokes phenomena~\cite{segur2012asymptotics,zhu2026nonlinear}.
In wave optics and semiclassical quantum mechanics, our RG approach could be applied to optical caustics, Landau--Zener transitions, quantum tunneling, and coalescing turning points at moderate parameters, as well as incorporate weak nonlinearity and dissipation~\cite{trinh2015coalescing}.
In fluid mechanics and pattern formation, exponentially small effects govern observables such as gravity-capillary wave drag, localized pattern snaking, and crystal growth selection~\cite{chapman2006gravity,chapman1998exponential,chapman2009localised}.
Because perturbative RG already handles slow algebraic manifolds in singular PDEs, it may provide a way to incorporate these exponentially small selection effects within the same calculation~\cite{chen1996renormalization,veysey2007simple}.
Finally, many strongly coupled and high-dimensional problems operate where scale separation weakens to order unity, including nonequilibrium dynamics and branch competition near projection caustics in generative models~\cite{sakamoto2026projection}.
While our RG approximations already perform well down to $\rho\sim\Order(1)$, combining them with the self-consistent expansion provides a natural way to push further into strong coupling with rapid convergence~\cite{remez2018divergent,zhu2025self}.

\section*{Acknowledgments}
This work was partially supported by a grant from the Simons Foundation (Grant number 662985, NG).
MZ also gratefully acknowledges support from the Simons Center for Geometry and Physics, Stony Brook University at which some of the research for this paper was performed.

\section*{AI Use Disclosure}
During the preparation of this work, the authors used GPT-5.6 Sol and GPT-6 Astra (OpenAI) to assist with parts of the calculations and coding, as well as Gemini 4 Neon (Google) to assist with manuscript revision.
The authors wrote the original draft, directed all prompts and workflows, and independently verified all derivations, numerical results and text revisions.

\appendix
\section{Variation of parameters and exact first-order closure}
\label{app:variation-parameters}
\label{app:perturbation-family}

To see why the first-order RG equation~\eqref{eq:perturbative-amplitude-flow} is exact, we derive it by variation of parameters.
We let $C_D$ and $C_S$ vary with $z$ in Eq.~\eqref{eq:finite-mode-reconstruction}, while requiring that $y'$ retain the form it would have for constant coefficients,
\begin{equation}
 \binom{y}{y'}=
 \begin{pmatrix}D_N&S_N\\D_N'&S_N'\end{pmatrix}
 \binom{C_D}{C_S}.
 \label{eq:finite-mode-state}
\end{equation}
Differentiating the first row and comparing with the second gives
\begin{equation}
 D_NC_D'+S_NC_S'=0.
 \label{eq:variation-parameters-condition}
\end{equation}
Differentiating the second row and using $\widehat{\mathcal L}_ND_N=\widehat{\mathcal L}_NS_N=0$, we find
\begin{equation}
 \widehat{\mathcal L}_Ny=D_N'C_D'+S_N'C_S'.
\end{equation}
Since $\widehat{\mathcal L}'$ involves at most one derivative, Eq.~\eqref{eq:finite-mode-state} gives $\widehat{\mathcal L}'y=C_Dr_{D,N}+C_Sr_{S,N}\equiv r_N$.
Thus Eq.~\eqref{eq:perturbative-operator-split} and the constraint~\eqref{eq:variation-parameters-condition} give
\begin{equation}
 \begin{pmatrix}D_N&S_N\\D_N'&S_N'\end{pmatrix}
 \binom{C_D'}{C_S'}=\binom{0}{-\epsilon r_N}.
\end{equation}
Inverting the matrix for $W_N\ne0$, we obtain
\begin{equation}
 C_D'=\epsilon\frac{S_N}{W_N}r_N,\qquad
 C_S'=-\epsilon\frac{D_N}{W_N}r_N,
\end{equation}
in agreement with Eq.~\eqref{eq:perturbative-amplitude-flow}.
Thus, although the solution contains higher powers of $\epsilon$, the exact coupling matrix is linear in $\epsilon$.
Setting $\epsilon=1$ therefore recovers the full amplitude equation~\eqref{eq:full-amplitude-equation} without approximation.

\section{Numerical implementation}
\label{app:amplitude-numerics}

For Figs.~\ref{fig:global-rg-flow} and \ref{fig:boundary-layer-verification}, we determine $C_D(0)$ and $C_S(0)$ from $\Ai$ and $\Ai'$ on the positive real axis using Eq.~\eqref{eq:finite-mode-state}.
We then integrate Eq.~\eqref{eq:angular-amplitude-components} around the circle by fourth-order Runge--Kutta.
At other angles we use $\Ai$ and $\Ai'$ only to check the two Stokes coefficients.
For these checks we use $\Delta\theta=2\pi/1440$ and a 100-digit Airy benchmark.

For Fig.~\ref{fig:boundary-layer-verification}(e), we evaluate the integral~\eqref{eq:reduced-integral} with $C_S(\theta=0)=0$ by composite five-point Gauss--Legendre quadrature in 80-digit arithmetic.
We compute the $L^2$ error in $C_S$ over $-3.5\le X\le3.5$ by the trapezoidal rule.

\section{Derivation of the terminant expansion}
\label{app:born-terminants}

Across the Stokes layer at $\theta_s=2\pi/3$, $C_S$ changes by order unity while $C_SS_N/D_N$ remains exponentially small.
To compare the two corrections for $(C_D^{(0)},C_S^{(0)})=(1,0)$, we divide Eq.~\eqref{eq:two-mode-remainder-renormalization} by the leading prefactor of $D_N$,
\begin{equation}
 2\sqrt\pi\,z^{1/4}\e^\zeta R_{D,N}
 =P_D(C_D-1)+P_S\e^{2\zeta}C_S .
 \label{eq:born-remainder}
\end{equation}
Integrating Eq.~\eqref{eq:full-amplitude-equation} from $+\infty$ to $\rho$ along the real $\zeta$-axis and then along the circle to $\zeta$ gives
\begin{equation}
 \begin{aligned}
 \binom{C_D-1}{\e^{2\zeta}C_S}
 &=\int_{+\infty}^{\zeta}\frac{Nu_N t^{-N-1}}{2\pi W_N(t)}
 \binom{P_S(t)}{-\e^{2(\zeta-t)}P_D(t)}\\
 &\quad\times\bigl[(-1)^{N+1}C_D(t)+\e^{2t}C_S(t)\bigr]\,\dd t .
 \end{aligned}
 \label{eq:born-weighted}
\end{equation}
For $0\leq\arg z\leq2\pi/3$, $\operatorname{Re}\zeta$ decreases along this path, so $|\e^{2(\zeta-t)}|\leq1$.
The factors $P_D$, $P_S$ and $1/W_N$ remain bounded [Eq.~\eqref{eq:leading-angular-factors}].
Thus each iteration multiplies the maximum correction by at most
\begin{equation}
 \begin{aligned}
 K&=cNu_N\int_{+\infty}^{\zeta}|t|^{-N-1}|\dd t|\\
 &\leq c(1+\pi N)u_N\rho^{-N}=\Order(\sqrt\rho\,\e^{-2\rho}),
 \end{aligned}
\end{equation}
with $c$ independent of $\rho$.
The first iteration inserts $(1,0)$ in the integrand of Eq.~\eqref{eq:born-weighted}.
For large $\rho$ the remaining iterations sum to at most $K^2/(1-K)$, so
\begin{equation}
 2\sqrt\pi\,z^{1/4}\e^\zeta(R_{D,N}-R_{D,N}^{(1)})
 =\Order(\rho\,\e^{-4\rho}).
 \label{eq:born-feedback-bound}
\end{equation}

The leading terminant comes from combining \emph{both} terms in Eq.~\eqref{eq:born-remainder}.
Apart from the common factor $(-1)^Nu_N$, the two corrections in the first column of Eq.~\eqref{eq:leading-CD-CS-integrals} give
\begin{equation}
 \begin{aligned}
 &\zeta^{-N}-N2^N\e^{2\zeta}\Gamma(-N,2\zeta)\\
 &\quad=2^N\e^{2\zeta}\Gamma(1-N,2\zeta)
 =\frac{2^{N+1}\pi}{\Gamma(N)}G_N(2\zeta).
 \end{aligned}
 \label{eq:born-gamma-rec}
\end{equation}
The change in $C_D$ cancels the endpoint term from the change in $C_S$, leaving $(-1)^NG_N(2\zeta)$ to leading order by Eq.~\eqref{eq:coefficient-flow-limit}.

For every fixed $m$, the error in Eq.~\eqref{eq:born-feedback-bound} is smaller than $\rho^{-m}\e^{-2\rho}$.
Thus this approximation agrees through $m$ terms with the classical terminant expansion~\cite[Eqs.~9.7.18--9.7.23]{NIST:DLMF}.
Since $S_N(z)=\e^{-\ii\pi/6}D_N(z\,\e^{-2\pi\ii/3})$, the same calculation with $\zeta\mapsto-\zeta$ gives the second remainder in Eq.~\eqref{eq:two-mode-terminants}.

\section{Accuracy of successive RG calculations}
\label{app:feedback-convergence}

Each RG calculation reproduces the same amplitude equation with exponentially weaker couplings.
We now estimate how rapidly these couplings decrease.
At step $j$ we use $a_j,b_j,g_j,d_j$ in Eq.~\eqref{eq:feedback-dyson-terms}.
Let $\lambda_j$ be the maximum of $|b_j/b|$ and $|g_j/g|$ over the interval, with $\lambda_0=1$.

In the layer $|\theta-\theta_s|\leq L/\sqrt{\rho}$ with fixed $L$, both integrals in $\mathcal U_1^{[j]}$ start at $\theta_0$ in the layer.
On the arc $[0,\theta_s]$ we integrate $g_j$ forward from $0$ and $b_j$ backward from $\theta_s$.
In both diagonal entries of $\mathcal V\mathcal U_1$ on this arc, $g$ is evaluated at $\theta_1$ and $b$ at $\theta_2\geq\theta_1$.
Factoring out the exponential at $\theta$ leaves
\begin{equation}
 \e^{2\rho[\cos(3\theta_2/2)-\cos(3\theta_1/2)]}
 \leq\e^{-9\rho(\theta_2-\theta_1)^2/\pi^2},
 \label{eq:ordered-feedback}
\end{equation}
since $\cos x-\cos y\geq2(y-x)^2/\pi^2$ for $0\leq x\leq y\leq\pi$.
The Gaussian integral on the arc and the width of the layer each cancel the factor $\sqrt\rho$ in Eq.~\eqref{eq:angular-elements-asymptotic}.
For bounded diagonal factors and their inverses, we obtain on either interval
\begin{equation}
 \begin{aligned}
 |(\mathcal U_1^{[j]})_{DS}|&\leq c\lambda_j\,\e^{-2\rho[1-\cos(3\theta/2)]},\\
 |(\mathcal U_1^{[j]})_{SD}|&\leq c\lambda_j\,\e^{-2\rho[1+\cos(3\theta/2)]}.
 \end{aligned}
 \label{eq:triangular-transfer-orders}
\end{equation}
The exponentials multiply to $\e^{-4\rho}$, so $\mathcal U_0^{[j]}+\mathcal U_1^{[j]}$ has a bounded inverse for $\lambda_j\leq1$.
Equations~\eqref{eq:feedback-normalization-RG} and~\eqref{eq:feedback-off-diagonal} then give
\begin{equation}
 \begin{aligned}
 |a_{j+1}|+|d_{j+1}|&\leq c\sqrt{\rho}\,\e^{-4\rho}\lambda_j^2,\\
 \lambda_{j+1}&\leq c\,\e^{-4\rho}\lambda_j^3 .
 \end{aligned}
 \label{eq:feedback-order-recursion}
\end{equation}
For sufficiently large $\rho$ the diagonal factors and their inverses are initially bounded by $2$.
These estimates preserve both this bound and $\lambda_j\leq1$, with $c$ independent of $j$ and $\rho$.
Iterating gives $\lambda_j\leq(c\,\e^{-4\rho})^{(3^j-1)/2}$.

On the arc we retain the final diagonal terms and normalize at $\theta_0=0$,
\begin{equation}
 \begin{aligned}
 \mathcal U^{[j]}(\theta)
 &=\biggl[\prod_{k=0}^{j-1}
 (\mathcal U_0^{[k]}+\mathcal U_1^{[k]})\biggr]\mathcal U_0^{[j]},\\
 \bC^{[j]}(\theta)
 &=\mathcal U^{[j]}(\theta)
 [\mathcal U^{[j]}(\theta_0)]^{-1}\bC(\theta_0),
 \end{aligned}
 \label{eq:feedback-recursive-solution}
\end{equation}
with $k=0$ on the left.
At $0$ only the upper off-diagonal entry of $\mathcal U_1^{[0]}$ can be nonzero, so the inverse of the first factor is $I-\mathcal U_1^{[0]}(0)$.
This supplies the initial $S\to D$ transfer.
On each subsequent arc we reverse the integration directions, continue $z^{3/2}$ and $z^{-1/4}$ and use the outgoing data from the previous arc.

For $k\geq1$ the factors differ from $I$ by $\Order(\lambda_k+\sqrt{\rho}\,\e^{-4\rho}\lambda_{k-1}^2)$.
These bounds are summable, so the product and its inverse stay bounded.
For bounded initial data, variation of parameters bounds the error on each arc by a constant times $\int(|b_j|+|g_j|)\,\dd\theta=\Order(\lambda_j)$.
In the layer we retain $g_j$ in the last integration, leaving only $\int|b_j|\,\dd\theta=\Order(\e^{-4\rho}\lambda_j)$.
For fixed $j$ these bounds give Eq.~\eqref{eq:feedback-layer-error} and the full-circle error $\Order(\e^{-2(3^j-1)\rho})$.
For fixed, sufficiently large $\rho$, both errors vanish as $j\to\infty$.

\section{Connection to Borel resummation and resurgence}
\label{app:ecalle-amplitudes}

Equation~\eqref{eq:coefficient-product-solution} gives the Borel transforms of the two formal series~\cite{dorigoni2019resurgence,aniceto2019primer},
\begin{equation}
 \widehat P_D(p)={}_2F_1\!\left(\tfrac16,\tfrac56;1;-\tfrac p2\right),
 \qquad \widehat P_S(p)=\widehat P_D(-p).
 \label{eq:ecalle-borel-pair}
\end{equation}
The second series reappears in the singularity of the first~\cite[Eq.~15.8.10]{NIST:DLMF},
\begin{equation}
 \widehat P_D(-2+t)=-\frac{\widehat P_S(t)}{2\pi}\log(t/2)+H(t),
 \label{eq:ecalle-local-singularity}
\end{equation}
where $H$ is analytic at $t=0$.
As $\theta$ increases through $2\pi/3$, the Laplace ray $\arg p=-\arg\zeta$ crosses the cut $(-\infty,-2]$ from below.
Subtracting the upper value of $\widehat P_D$ from the lower gives $\ii\widehat P_S(p+2)$.
The shift by $2$ in the Laplace integral supplies the factor $\e^{2\zeta}$ that converts $\e^{-\zeta}$ into $\e^\zeta$.
Thus the Borel sums $\mathcal D_-$ and $\mathcal D_+$ before and after crossing satisfy $\mathcal D_- -\mathcal D_+=\ii\mathcal S$, where $\mathcal S$ is the same subdominant mode on both sides.
This gives the Stokes jump in Eq.~\eqref{eq:RG-resurgent-Stokes-map}.

At finite $\rho$, matching $y$ and $y'$ in Eq.~\eqref{eq:finite-mode-state} gives $\bC=Q_N^\pm(c_D^\pm,c_S^\pm)^{\mathsf T}$, where
\begin{equation}
 Q_N^\pm=
 \begin{pmatrix}D_N&S_N\\D_N'&S_N'\end{pmatrix}^{-1}
 \begin{pmatrix}\mathcal D_\pm&\mathcal S\\
 \mathcal D_\pm'&\mathcal S'\end{pmatrix}.
 \label{eq:feedback-projection}
\end{equation}
For $\theta_-<\theta_s<\theta_+$ the RG evolution is therefore
\begin{equation}
 \mathcal U(\theta_+,\theta_-)
 =Q_N^+(\theta_+)
 \begin{pmatrix}1&0\\\ii&1\end{pmatrix}
 [Q_N^-(\theta_-)]^{-1}.
 \label{eq:feedback-borel-transfer}
\end{equation}
As $\theta_\pm\to\theta_s$, the change of basis cancels the jump exactly, leaving $C_D$ and $C_S$ continuous.

For $\Ai$, the conditions $C_D\to1$ and $\e^{2\zeta}C_S\to0$ as $\zeta\to+\infty$ in Eq.~\eqref{eq:born-weighted} select the same decaying solution as $(c_D^-,c_S^-)=(1,0)$.
Uniqueness of the angular evolution and convergence of the RG iteration (Appendix~\ref{app:feedback-convergence}) then give Eq.~\eqref{eq:feedback-borel-limit}.

\bibliography{rainbow}

\end{document}